\documentclass[aps,prd,reprint,superscriptaddress,amsmath,amssymb,nofootinbib,nobibnotes]{revtex4-2}
\pdfoutput=1
\usepackage{graphicx}
\usepackage{xcolor}
\usepackage{microtype}
\usepackage[hidelinks]{hyperref}
\hypersetup{
 pdftitle={Probing C-odd, P-even interference in eta to pi+ pi- gamma},
 pdfauthor={Chao-Qiang Geng, Chia-Wei Liu, Bin Wu}
}

\newcommand{\dd}{\mathrm{d}}
\newcommand{\Meta}{M_\eta}
\newcommand{\Mpi}{m_\pi}
\newcommand{\revision}{\color{black}} 

\begin{document}

\title{\texorpdfstring{Probing $C$-odd, $P$-even interference in $\eta\to\pi^+\pi^-\gamma$}%
{Probing C-odd, P-even interference in eta to pi+ pi- gamma}}

\author{Chao-Qiang Geng} 
\affiliation{School of Fundamental Physics and Mathematical Sciences,
Hangzhou Institute for Advanced Study, UCAS, Hangzhou 310024, China}

\author{Chia-Wei Liu} 
\affiliation{School of Fundamental Physics and Mathematical Sciences,
Hangzhou Institute for Advanced Study, UCAS, Hangzhou 310024, China}

\author{Bin Wu}
\email{wubin25@mails.ucas.ac.cn}
\affiliation{School of Fundamental Physics and Mathematical Sciences,
Hangzhou Institute for Advanced Study, UCAS, Hangzhou 310024, China}
\affiliation{Institute of Theoretical Physics, UCAS, Beijing 100190, China}
\affiliation{University of Chinese Academy of Sciences, 100190 Beijing, China}

\begin{abstract}
We test $C$-odd, $P$-even interactions in $\eta\to\pi^+\pi^-\gamma$
by counting photons in the $\pi^+$ and $\pi^-$ hemispheres in the
dipion rest frame. A reanalysis of WASA-at-COSY data yields a counting asymmetry
$A_{LR}=(-2.66\pm1.04)\%$.
{\revision Counting gives projected $1\sigma$ sensitivities to $A_{LR}$ of
$2.23\times10^{-3}$ at BESIII and $1.20\times10^{-4}$ at the Super
Tau-Charm Facility (STCF). For P and D waves, the first angular moment
reduces both statistical uncertainties by $16\%$.}
In chiral perturbation theory we find that a photon--gluon tensor
interaction induces the same D-wave coupling in $\eta\to\pi^+\pi^-\gamma$
and $\eta\to\pi^0\pi^0\gamma$.
The projected constraint is stronger in the charged mode at both facilities.
\end{abstract}

\maketitle

\section{Introduction}
\label{sec:introduction}

Searches for electric dipole moments (EDMs) set stringent limits on
$CP$ violation in flavor-conserving processes~\cite{Chupp:2019EDM}.
In the strange sector, BESIII has probed the $\Lambda$ EDM through angular
correlations in $J/\psi\to\Lambda\bar\Lambda$~\cite{BESIII:2026LambdaEDM}.
The same $J/\psi$ sample could also probe a strange-quark EDM of
$|d_s|\sim10^{-18}\,e\cdot\mathrm{cm}$ through
$\gamma^*\to K^+K^-\pi^0$~\cite{Geng:2026EDM}. The neutron EDM bound~\cite{Abel:2020nEDM} is much
stronger. With the central lattice value of the strange tensor
charge~\cite{Gupta:2018tensor} and no cancellations, it implies
$|d_s|\lesssim7\times10^{-24}\,e\cdot\mathrm{cm}$.
These limits apply directly to interactions that are $C$ even and $P$ odd,
as an EDM is. An interaction that is $C$ odd and $P$ even also violates $CP$,
but it induces an EDM only together with a source of parity violation, such
as the weak interaction~\cite{Kurylov:EDM}. This second class of $CP$
violation therefore calls for a direct test.

The decay $\eta\to\pi^+\pi^-\gamma$ provides one. In the rest frame of the
pion pair, $C$ conservation requires equal numbers of photons in the $\pi^+$
and $\pi^-$ hemispheres, which correspond to opposite signs of the pion
energy difference in the $\eta$ rest frame~\cite{Barrett:Truong}.
Measurements of this asymmetry in the 1970s reached a precision of
$6\times10^{-3}$~\cite{Thaler:1972,Jane:1974}.
WASA-at-COSY later measured the photon angular distribution and compared it
with the P-wave prediction~\cite{WASA:2012PiPiGamma}. The same distribution was also compared with predictions
from resonance chiral theory~\cite{Kimura:2018Dalitz}. Neither study, however, extracted the charge asymmetry
from the angular distribution. The full angular coverage of the WASA data allows us to compare
the yields in opposite bins. Their sum removes the $C$-odd interference, while their difference isolates it.

In this work we extract the asymmetry from the WASA data and relate it to
$C$-odd, $P$-even interactions. In the dominant decay amplitude the pion pair is in a P
wave~\cite{Stollenwerk:2011zz}, while a $C$-violating interaction
produces a D wave. The two waves interfere through the relative phase from
$\pi\pi$ rescattering~\cite{Akdag:2022rhu}.
For these two waves we find that the counting asymmetry is
$A_{LR}=(15/8)\langle\cos\theta_+\rangle$, where $\theta_+$ is the
angle between the photon and the $\pi^+$ in the dipion rest frame.
Using the angle of each event instead of counting thus reduces the
statistical uncertainty by $16\%$, without any input on the mass dependence
of either wave. The projected $1\sigma$ uncertainties on $A_{LR}$ are then
$1.87\times10^{-3}$ at BESIII and $1.00\times10^{-4}$ at the Super Tau-Charm
Facility (STCF). The same D-wave couplings enter the rate of
$\eta\to\pi^0\pi^0\gamma$ in a different combination, so the two channels
complement each other.

In Sec.~\ref{sec:amplitudes} we derive the expression for the charge asymmetry $A_{LR}$ in $\eta\to\pi^+\pi^-\gamma$ and analyze the WASA
data.
In Sec.~\ref{sec:models} we relate this asymmetry to $C$-odd, $P$-even operators and compare
the sensitivities to these operators in this channel
with those in $\eta\to\pi^0\pi^0\gamma$ and
$\eta\to\pi^+\pi^-\pi^0$. 
We conclude in Sec.~\ref{sec:conclusion}.

\section{Charge asymmetry in \texorpdfstring{$\eta\to\pi^+\pi^-\gamma$}{eta to pi+ pi- gamma}}
\label{sec:amplitudes}

If $C$ is conserved, the rate of $\eta\to\pi^+\pi^-\gamma$ does not
change when the $\pi^+$ and $\pi^-$ are exchanged. We test this symmetry with
the angle $\theta_+$ between the photon and the $\pi^+$ in the rest frame of
the pion pair (dipion).
For $\eta(P)\to\pi^+(p_+)\pi^-(p_-)\gamma(k,\epsilon)$ we take the
dipion invariant mass squared $s=(p_++p_-)^2$ and
$z_+=\cos\theta_+$ as independent variables.
Exchanging the pions reverses $z_+$ at fixed $s$, so a term in the
rate that is odd in $z_+$ violates $C$. The sign of $z_+$ also tells which pion
is more energetic.
Writing $s_\pm=(P-p_\pm)^2$, we have
$s_+-s_-=(\Meta^2-s)\sqrt{1-4\Mpi^2/s}\,z_+$, where $\Mpi$ is the charged
pion mass. Thus $z_+>0$ corresponds to $E_{\pi^+}<E_{\pi^-}$ in the
$\eta$ rest frame.

The odd term arises from the interference of two partial waves.
When parity is conserved, the amplitude has the form
$\mathcal M=\epsilon_{\alpha\beta\mu\nu}\epsilon^{*\alpha}k^\beta
p_+^\mu p_-^\nu F_M(s,z_+)$, with $\epsilon_{0123}=+1$.
It is called magnetic because in the $\eta$ rest frame it is proportional
to $(\boldsymbol k\times\boldsymbol\epsilon^*)\cdot\boldsymbol p_+$, a coupling
to the magnetic field of the photon.
The photon has helicity $\pm1$ and the $\eta$ has no spin, so the dipion must
carry angular momentum $\ell\geq1$. In the expansion
	$F_M=\sum_{\ell\geq1}P'_\ell(z_+)F_\ell(s)$, partial waves with odd $\ell$ conserve $C$, while those with
	even $\ell$ violate it. The
	lowest waves of each type are the P wave $F_1$ and the D wave $F_2$, respectively.
Keeping these two gives $F_M=F_1+3z_+F_2$ and
\begin{equation}
\begin{aligned}
 \frac{\dd^2\Gamma}{\dd s\,\dd z_+}
 &=\frac{s(\Meta^2-s)^3}{2^{13}\pi^3\Meta^3}
 \left(1-\frac{4\Mpi^2}{s}\right)^{3/2}(1-z_+^2)\\
 &\quad{}\times\bigl[|F_1|^2+6z_+\operatorname{Re}(F_1^*F_2)
 +9z_+^2|F_2|^2\bigr].
\end{aligned}
\label{eq:density}
\end{equation}
The term linear in $z_+$ is odd under $C$ and even under $P$, so it violates
$CP$. Like a direct $CP$ asymmetry, it requires a strong phase. With $\pi\pi$ rescattering phases $\delta_1$ and $\delta_2$ for the two waves, the interference term $\operatorname{Re}(F_1^*F_2)$ is proportional to $\sin(\delta_1-\delta_2)$.
Without
rescattering, hermiticity makes $F_1$ real and the $CP$-odd $F_2$
imaginary~\cite{Akdag:2022rhu}, so the interference term $\operatorname{Re}(F_1^*F_2)$ vanishes.

The Standard Model (SM) contribution to the term odd in $z_+$ is negligible.
At first order in $G_F$, the weak interaction can generate a $P$-odd,
$CP$-conserving electric amplitude~{\revision\cite{Herczeg:1973Weak}}, in
which the pions couple to the electric field of the photon.
Its interference with the magnetic amplitude vanishes upon summing over
photon polarizations~\cite{Geng:2002Polarization}, and its squared magnitude is even in $z_+$.
In this flavor-diagonal decay, the Cabibbo--Kobayashi--Maskawa
phase can generate the required $CP$ violation only at order
$G_F^2$ or higher~\cite{Mannel:2012EDM}.
We therefore neglect these weak contributions.

To measure the odd term we compare the two hemispheres.
We denote the rates for $z_+>0$ and $z_+<0$ by $\Gamma_+$ and
$\Gamma_-$, respectively. Integrating Eq.~\eqref{eq:density} gives
\begin{equation}
\begin{aligned}
 A_{LR}&\equiv\frac{\Gamma_+-\Gamma_-}{\Gamma_++\Gamma_-}\\
 &=\frac94\,\frac{\langle\operatorname{Re}(F_2/F_1)\rangle_{\rm SM}}
 {1+\tfrac95\langle|F_2/F_1|^2\rangle_{\rm SM}}
 =\frac{15}{8}\langle z_+\rangle ,
\end{aligned}
\label{eq:ALR}
\end{equation}
where $\langle\cdots\rangle_{\rm SM}$ denotes an average over the
normalized SM spectrum in $s$ and $\langle z_+\rangle$ is the mean
over all signal events.
The last step follows because the odd term has the same angular dependence
$z_+(1-z_+^2)$ at every $s$. Its integrals with weights
$\operatorname{sgn}(z_+)$ and $z_+$ are $1/2$ and $4/15$, giving the
factor $15/8$.
This fixed angular dependence of the P--D interference term is useful in two ways. It lets us check whether an
observed imbalance comes from P--D interference, which we do with the WASA
data. It also lets us obtain $A_{LR}$ from the mean of $z_+$ with a smaller
error, which we use for BESIII and STCF.

\begin{figure}[t]
 \centering
\includegraphics[width=\columnwidth]{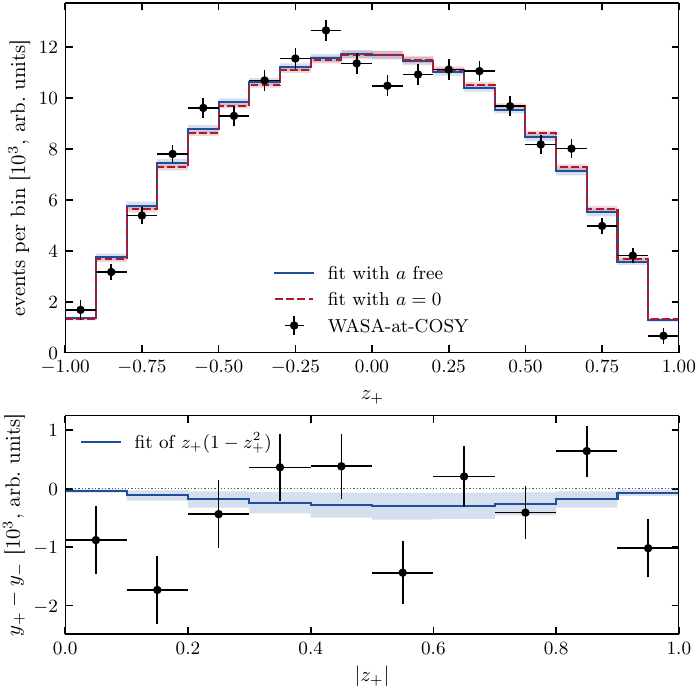}
 \caption{WASA yields fitted with the odd
 coefficient $a$ free (solid) or zero (dashed). The lower panel shows the
 difference $y_+-y_-$ between bins at $+|z_+|$ and $-|z_+|$ and the fit
 to $z_+(1-z_+^2)$. Bars give statistical errors and bands the
 $1\sigma$ uncertainties of the fitted bin averages.}
 \label{fig:wasa}
\end{figure}

To analyze the WASA angular distribution,
we digitize the 20 bins of width $0.1$ in the upper panel of
Fig.~6 of Ref.~\cite{WASA:2012PiPiGamma}. The yields are corrected
for acceptance and background, and the published $\cos\theta$ is our
$z_+$. Summing the bin yields in each hemisphere gives
$A_{LR}=(-2.66\pm1.04)\%$, treating the statistical errors of different
bins as independent.
To see whether this imbalance has the expected shape,
we fit the bin averages of $(1-z_+^2)(1+a z_++\beta z_+^2)$
with a free normalization. The odd coefficient $a$ describes P--D
interference, and the curvature $\beta$ allows for corrections to the even
part of the distribution. We find $a=-0.0347\pm0.0254$ and
$\beta=0.180\pm0.058$, with $\chi^2/\mathrm{dof}=48.6/17$.
The fitted distribution gives $A_{LR}=3a/[8(1+\beta/5)]
=(-1.26\pm0.92)\%$, about half of the counting value. 

A free $a$ improves the fit in Fig.~\ref{fig:wasa} by $1.4\sigma$,
lowering $\chi^2$ by $1.87$ relative to $a=0$. 
The even part of the
distribution cancels in the differences between opposite bins. To examine the odd term of the distribution directly, we fit the
10 differences to the bin of integral of $z_+(1-z_+^2)$ with one normalization and
give $\chi^2/\mathrm{dof}=25.2/9$. Higher partial
waves add a term proportional to $z_+^3(1-z_+^2)$, which gives $24.3/8$ and is
not resolved by the present data. Larger samples can determine the D wave and
test for higher waves.
For such samples we compare two ways to measure $A_{LR}$.
For $A_{LR}\ll1$, counting has the error $1/\sqrt N$ for $N$ events and applies for any partial
waves. The other method uses the first moment $\langle z_+\rangle$ and relies on
the P--D shape. For independent events with uniform acceptance,
the pure P wave gives $\langle z_+^2\rangle=1/5$ and hence an error of
$\sqrt{45}/(8\sqrt N)$ on $A_{LR}$, which is $16\%$ smaller.
Table~\ref{tab:asymmetry} gives both errors.

\begin{table}[tb]
 \caption{Projected $1\sigma$ statistical sensitivities to $A_{LR}$
 from counting ($1/\sqrt N$) and the first moment ($\sqrt{45}/(8\sqrt N)$).
 The first row uses the effective sample size of the early measurements.}
 \label{tab:asymmetry}
\begin{ruledtabular}
\begin{tabular}{lrrr}
 Sample & $\sqrt N$ & Counting & First moment\\
 \hline
 1970s average & $250$ & {\revision $4.00\times10^{-3}$} & {\revision $3.35\times10^{-3}$}\\
 BESIII & $449$ & {\revision $2.23\times10^{-3}$} & {\revision $1.87\times10^{-3}$}\\
 STCF & $8364$ & {\revision $1.20\times10^{-4}$} & {\revision $1.00\times10^{-4}$}\\
\end{tabular}
\end{ruledtabular}
\end{table}

Compared with the measurements of the 1970s, BESIII would nearly halve the
uncertainty on $A_{LR}$ and STCF would reduce it by a factor of about 30.
The sample sizes in Table~\ref{tab:asymmetry} are obtained as follows.
For BESIII, we use the
$(2.018\pm0.005)\times10^5$ signal events
reconstructed from a sample of $(1.0087\pm0.0044)\times10^{10}$
$J/\psi$ decays, with an efficiency of $42.86\%$~\cite{BESIII:2021EtaBF}.
For STCF, we take $\mathcal B(J/\psi\to\gamma\eta)
=(1.096\pm0.001\pm0.019)\times10^{-3}$~\cite{BESIII:2023Radiative}, $\mathcal B(\eta\to\pi^+\pi^-\gamma)=(4.38\pm0.02\pm0.10)\%$~\cite{BESIII:2021EtaBF}, and the BESIII efficiency.
At $E_{\rm cm}=3.097\,\mathrm{GeV}$ the projected $3.4\times10^{12}$
$J/\psi$ decays per $1\,\mathrm{ab}^{-1}$~\cite{STCF:2023CDR} then give
$7.0\times10^7$ signal events.
As a check, the same inputs give $2.08\times10^5$ events for the BESIII
sample, close to the observed yield.
The uncertainty of $0.004$ in the Particle Data Group (PDG)
average~\cite{ParticleDataGroup:2026cfk} of the 1970s measurements
corresponds to $\sqrt N=250$ for counting.

\section{Constraints on \texorpdfstring{$C$}{C}-odd interactions}
\label{sec:models}

To connect $A_{LR}$ to new physics, we consider the two
	classes of flavor-conserving, $C$-odd, $P$-even 
	operators that first appear at dimension seven in the low-energy effective field theory
(LEFT)~\cite{Akdag:2022rhu}, which holds below the electroweak scale. They
enter the Lagrangian as
\begin{equation}
\begin{aligned}
 \mathcal L\supset\frac{v}{\Lambda^4}\Big[&
 \sum_{\psi,\chi}c^{(a)}_{\psi\chi}
 (\bar\psi\overleftrightarrow D_\mu\gamma_5\psi)(\bar\chi\gamma^\mu\gamma_5\chi)\\
 &+\sum_q c^{(b)}_q\,\bar qT^A\sigma^{\mu\nu}q\,F_{\mu\rho}G_\nu^{A\,\rho}
 \Big].
\end{aligned}
\label{eq:LEFT}
\end{equation}
Here $v=246.22\,\mathrm{GeV}$ is the Higgs vacuum expectation value,
$\Lambda$ is the new-physics scale, the coefficients $c^{(a)}_{\psi\chi}$ and
$c^{(b)}_q$ are real, and the sums run over $u,d,s$. The photon and gluon field
strengths are $F$ and $G$, $T^A$ are the color generators and
$\overleftrightarrow D_\mu=\overrightarrow D_\mu-\overleftarrow D_\mu$.
The first operator contains four quarks, and the second couples a quark tensor
current to a photon and a gluon.

In chiral perturbation theory (ChPT) both operators generate the D wave at order
$p^6$, where $p$ is a meson momentum.
Bose symmetry then requires the pion pair to have isospin $I=0$ or
$2$, and we denote the corresponding couplings by $c_0(s)$ and $c_2(s)$. The D
wave is
\begin{equation}
 F_2(s)=-\frac{iv\,[c_0(s)+c_2(s)]}{3\Lambda_\chi^2\Lambda^4}
 (\Meta^2-s)\sqrt{1-\frac{4\Mpi^2}{s}},
\label{eq:Dwave}
\end{equation}
where $\Lambda_\chi=4\pi F_0$ is the chiral scale and
$F_0\simeq F_\pi=92.32\,\mathrm{MeV}$~\cite{ParticleDataGroup:2026cfk}.
The factor $-i$ reflects the relative $CP$-odd phase
between the D and SM P waves. Chiral matching to Eq.~\eqref{eq:LEFT} at $s=0$, where the couplings are real, gives
\begin{equation}
\begin{aligned}
 c_0(0)={}&\sqrt{\tfrac23}\frac{\Lambda_\chi^2}{F_0^3}
 \Big[\tfrac{8e}{3}g_1^{(a)}(c^{(a)}_{uu}-c^{(a)}_{dd})\\
 &-\tfrac{16e}{3}g_2^{(a)}
 (2c_{uu}^{(a)}-c_{dd}^{(a)}+c_{ss}^{(a)})\\
 &-g^{(b)}(c^{(b)}_u+c^{(b)}_d-c^{(b)}_s)\Big],\\
 c_2(0)={}&\sqrt{\tfrac23}\frac{\Lambda_\chi^2}{F_0^3}
 \tfrac{4e}{3}g_1^{(a)}(c^{(a)}_{uu}-c^{(a)}_{dd}),
\end{aligned}
\label{eq:matching}
\end{equation}
where $g_1^{(a)}$, $g_2^{(a)}$ and $g^{(b)}$ are low-energy constants. The
first two are $\bar g_7^{(a)}$ and $\bar g_8^{(a)}$ of
Ref.~\cite{Akdag:2022rhu}, defined in Eqs.~(5.54) and (5.68) there. That
work does not construct the $p^6$ term of the photon--gluon operator. We construct a lowest-order chiral realization of this operator and define
$g^{(b)}$ by its $\eta\pi\pi\gamma$ part
\begin{equation}
 \mathcal L^{(b)}=-\frac{v\,g^{(b)}}{\Lambda^4F_0^3}\,
 \tilde F_{\mu\nu}\operatorname{tr}(\partial^\mu\Phi\,\partial^\rho\Phi)
 \sum_q c^{(b)}_q\,\partial^\nu\partial_\rho\Phi_{qq}.
\label{eq:tensor}
\end{equation}
Here $\tilde F_{\mu\nu}=\tfrac12\epsilon_{\mu\nu\rho\sigma}F^{\rho\sigma}$,
and $\Phi$ is the Hermitian matrix of the pseudoscalar
nonet~\cite{Kaiser:2000gs}, given in Eq.~(4.4) of
Ref.~\cite{Akdag:2022rhu}. Its $\eta$ component is proportional to
$\mathrm{diag}(1,1,-1)$, which corresponds to
$\eta=(u\bar u+d\bar d-s\bar s)/\sqrt3$. The pion pair comes from
the trace term in Eq.~\eqref{eq:tensor} and has $I=0$, so the photon--gluon operator contributes only to $c_0(s)$
and induces the same D-wave coupling in $\eta\to\pi^+\pi^-\gamma$ and
$\eta\to\pi^0\pi^0\gamma$.

We assume $\rho(770)$ and $f_2(1270)$ dominate the P wave and $I=0$ D wave rescattering, respectively. We include them through
{\setlength{\arraycolsep}{1pt}
\begin{eqnarray}
 F_1(s)&=&F_1(0)\left(1+\frac{s}{2m_\rho^2}\right)
 \Bigg[1-\frac{s}{m_\rho^2}\nonumber\\
 &&{}-i\frac{\Gamma_\rho}{\sqrt{s}}
 \left(\frac{s-4m_{\pi^+}^2}{m_\rho^2-4m_{\pi^+}^2}\right)^{3/2}\Bigg]^{-1},
 \label{eq:FSI}\\
 c_0(s)&{}={}&c_0(0)
 \Bigg[1-\frac{s}{m_{f_2}^2}-i\frac{\Gamma_{\pi\pi}}{\sqrt{s}}\nonumber\\
 &&{}\times
 \frac{2(s-4m_{\pi^+}^2)^{5/2}+(s-4m_{\pi^0}^2)^{5/2}}
 {2(m_{f_2}^2-4m_{\pi^+}^2)^{5/2}+(m_{f_2}^2-4m_{\pi^0}^2)^{5/2}}
 \Bigg]^{-1},\nonumber\\
 c_2(s)&{}={}&c_2(0),\nonumber
\end{eqnarray}}%
where terms below the $\pi\pi$ threshold are set to zero. From here on,
$c_0$ and $c_2$ without an argument denote the values at $s=0$. The form of $F_1$ combines a direct
$\eta\pi\pi\gamma$ coupling with $\rho$ exchange~\cite{Venugopal:1997ru}.
Its normalization $F_1(0)=(6.48\pm0.15)\,\mathrm{GeV}^{-3}$~\cite{Geng:2025HLS}
follows from the Wess--Zumino--Witten
term~\cite{Wess:1971yu,Witten:1983tw}. We use the PDG masses, the $\rho$
width $\Gamma_\rho=147.4\,\mathrm{MeV}$ and
$\Gamma_{\pi\pi}=\Gamma(f_2\to\pi\pi)=0.843\times186.6\,\mathrm{MeV}$~\cite{ParticleDataGroup:2026cfk}.
The imaginary parts of the denominators generate the strong phases. Specifically, the phase
difference comes mainly from the P wave, since the $f_2$ phase stays below
$0.17^\circ$ in the decay region and the $I=2$ phase, which we neglect, is below
$0.01^\circ$~\cite{Pelaez:2024D2}.

Integrating Eq.~\eqref{eq:density} to first order in the couplings $c_0$ and $c_2$, we
obtain
\begin{equation}
 A_{LR}\simeq-4.335\times10^{-2}(c_0+0.899\,c_2)
 \left(\frac{1\,\mathrm{GeV}}{\Lambda}\right)^4.
\label{eq:charged}
\end{equation}
The precision of the 1970s measurements in Table~\ref{tab:asymmetry} thus
corresponds to a $1\sigma$ sensitivity of $0.0923$ to
$|c_0+0.899\,c_2|(1\,\mathrm{GeV}/\Lambda)^4$. The corresponding precisions for BESIII and STCF are given in Table~\ref{tab:limits}.

The neutral channel $\eta\to\pi^0\pi^0\gamma$ gives access to a second
combination of $c_0$ and $c_2$. Two identical pions cannot form a P wave, so
there is no P–D interference and the rate itself measures the squared D wave.
Isospin symmetry gives this wave from the charged one by $c_2\to-2c_2$ with
$c_0$ unchanged. With the physical pion masses we obtain
{\setlength{\arraycolsep}{1pt}
\begin{eqnarray}
 \mathcal B(\eta\to\pi^0\pi^0\gamma)
 &\simeq&1.974\times10^{-2}
 \left(\frac{1\,\mathrm{GeV}}{\Lambda}\right)^8\label{eq:neutral}\\
 &&{}\times\left[
 (c_0-1.82\,c_2)^2+4.96\times10^{-4}c_0^2
 \right],\nonumber
\end{eqnarray}}%
where the small $c_0^2$ term arises from the $s$ dependence of
$c_0(s)$ and is neglected below. The Crystal Ball limit
$\mathcal B(\eta\to\pi^0\pi^0\gamma)<5.0\times10^{-4}$ at $90\%$ confidence~\cite{CrystalBall:2005C}
gives $|c_0-1.82\,c_2|(1\,\mathrm{GeV}/\Lambda)^4<0.159$. For BESIII and
STCF we take $1/\sqrt{N_\eta}$ as the $1\sigma$ sensitivity to the branching
fraction. The number of produced $\eta$ mesons,
$N_\eta=N_{J/\psi}\mathcal B(J/\psi\to\gamma\eta)$, is $1.11\times10^7$ at
BESIII and $3.73\times10^9$ at STCF. Table~\ref{tab:limits} compares the sensitivities to the different coupling combinations in the two
channels. The charged one is more sensitive at both facilities, because
$A_{LR}$ is linear in the couplings while the neutral rate is quadratic.

\begin{table}[tb]
	\caption{Projected $1\sigma$ sensitivities {\revision to the coupling combinations}
		for $\eta\to\pi^+\pi^-\gamma$ (counting and first moment)
		and $\eta\to\pi^0\pi^0\gamma$ (branching fraction).}
	\label{tab:limits}
	\revision
	\setlength{\tabcolsep}{3pt}
	\renewcommand{\arraystretch}{1.13}
	\begin{ruledtabular}
		\begin{tabular}{lccc}
			& \multicolumn{2}{c}{\footnotesize $|c_0+0.899\,c_2|(1\,\mathrm{GeV}/\Lambda)^4$}
			& {\footnotesize $|c_0-1.82\,c_2|(1\,\mathrm{GeV}/\Lambda)^4$}\\
			\cline{2-3}\cline{4-4}
			Sample & Counting & First moment & Branching fraction\\
			\hline
			BESIII & $5.14\times10^{-2}$ & $4.31\times10^{-2}$ & $1.23\times10^{-1}$\\
			STCF   & $2.76\times10^{-3}$ & $2.31\times10^{-3}$ & $2.88\times10^{-2}$\\
		\end{tabular}
	\end{ruledtabular}
\end{table}

The decay $\eta\to\pi^+\pi^-\pi^0$ tests the four-quark operator through a
different combination of coefficients. The photon--gluon operator contributes to this decay only
through a virtual photon, and we neglect it here. The leading $C$-odd, $P$-even
amplitude~\cite{Akdag:2022rhu} has total isospin $I=2$ and reads
\begin{equation}
\begin{aligned}
 \mathcal M_2&=4i\sqrt{\tfrac23}\,\frac{v\Lambda_\chi}{\Lambda^4}\,
 c_{3\pi}^{(a)}(s_+-s_-),\\
 c_{3\pi}^{(a)}&=\frac{g_{3\pi,1}^{(a)}-g_{3\pi,2}^{(a)}}{F_0^4\Lambda_\chi}
 \left(c_{uu}^{(a)}-c_{ud}^{(a)}-c_{du}^{(a)}+c_{dd}^{(a)}\right),
\end{aligned}
\label{eq:3pi}
\end{equation}
where the low-energy constants $g_{3\pi,1}^{(a)}$ and $g_{3\pi,2}^{(a)}$
are independent of those in Eq.~\eqref{eq:matching}. The $I=0$ amplitude starts
at order $p^6$ and has little effect on the extraction of the $I=2$
coupling~\cite{Shi:2024Eta3pi}. The $I=2$ amplitude interferes with the SM
one, which has $I=1$ and is proportional to
$m_d-m_u$~\cite{Gasser:1985Eta,Colangelo:2018Eta}. We define the counting asymmetry $A_{LR}^{3\pi}$ with events at $s_+<s_-$ counted as positive.
The dispersive result with three-pion final-state rescattering~\cite{Akdag:2021Dalitz}
gives $0.0936\,\mathrm{GeV}^2$ times the coefficient of $i(s_+-s_-)$ in
$\mathcal M_2$, or
\begin{equation}
 A_{LR}^{3\pi}\simeq87.3\,c_{3\pi}^{(a)}
 \left(\frac{1\,\mathrm{GeV}}{\Lambda}\right)^4.
\label{eq:3piALR}
\end{equation}
KLOE-2 measured
$A_{LR}^{3\pi}=(-0.050\pm0.045{}^{+0.050}_{-0.110})\%$~\cite{KLOE:2016Dalitz}
and BESIII $(0.114\pm0.131\pm0.001)\%$~\cite{BESIII:2023Dalitz}. With
the larger KLOE-2 systematic error, the $1\sigma$ sensitivities to
$|c_{3\pi}^{(a)}|(1\,\mathrm{GeV}/\Lambda)^4$ are $1.36\times10^{-5}$ and
$1.50\times10^{-5}$. Scaling the $631{,}686$ BESIII candidates by the ratio of
$J/\psi$ yields gives $2.13\times10^8$ events at STCF and a statistical
sensitivity of $7.85\times10^{-7}$.

\section{Conclusions}
\label{sec:conclusion}

In $\eta\to\pi^+\pi^-\gamma$ the difference between the numbers of
photons in the two pion hemispheres tests $C$ violation with parity
conserved. The WASA data give $A_{LR}=(-2.66\pm1.04)\%$ by
counting and $(-1.26\pm0.92)\%$ from the angular fit.
Since the preference for P--D interference is $1.4\sigma$, we do
not interpret the imbalance as a signal of a $C$-violating D wave. Larger samples can
test it with better precision.
For P and D waves the first moment determines the same asymmetry
with a $16\%$ smaller statistical error than counting and would reach
$1.87\times10^{-3}$ at BESIII and $1.00\times10^{-4}$ at STCF.

The derivative four-quark and photon--gluon tensor operators generate
the same D wave at order $p^6$ in chiral perturbation theory.
No single channel can separate them.
The charged and neutral radiative decays probe complementary combinations of the $I=0$ and $I=2$ D-wave couplings, and the
three-pion decay probes an independent combination of four-quark
coefficients. For the tensor interaction alone, both radiative modes
constrain the same coupling, and the charged mode does so better at both
BESIII and STCF. The reason is the scaling with the sample size.
The neutral branching fraction is
quadratic in this coupling, so our $1/\sqrt{N_\eta}$ estimate implies
a coupling sensitivity proportional to $N_\eta^{-1/4}$, whereas P--D
interference in the charged mode gives $N_\eta^{-1/2}$.

\begin{acknowledgments}
This work was supported in part by the National Natural Science Foundation of China (Grant Nos.~12547104
and 12575096). 
\end{acknowledgments}


\begin{thebibliography}{99}
\widowpenalty=10000
\clubpenalty=10000

\bibitem{Chupp:2019EDM}
    T.~E.~Chupp, P.~Fierlinger, M.~J.~Ramsey-Musolf and J.~T.~Singh,
    Electric dipole moments of atoms, molecules, nuclei, and particles,
    \href{https://doi.org/10.1103/RevModPhys.91.015001}
    {Rev.\ Mod.\ Phys. \textbf{91}, 015001 (2019)}.

\bibitem{BESIII:2026LambdaEDM}
    M.~Ablikim \textit{et al.} (BESIII),
    Measurement of the $\Lambda$ electric dipole moment with an entangled baryon-antibaryon system,
    \href{https://doi.org/10.1126/science.adx7334}
    {Science \textbf{393}, 1027 (2026)}.

\bibitem{Geng:2026EDM}
    C.-Q.~Geng, X.-N.~Jin, C.-W.~Liu and B.~Wu,
    Strange quark electric dipole moment with topological anomalies,
    \href{https://doi.org/10.1103/rvzl-q4t1}
    {Phys.\ Rev.\ D \textbf{113}, 115051 (2026)}.

\bibitem{Abel:2020nEDM}
    C.~Abel \textit{et al.},
    Measurement of the Permanent Electric Dipole Moment of the Neutron,
    \href{https://doi.org/10.1103/PhysRevLett.124.081803}
    {Phys.\ Rev.\ Lett. \textbf{124}, 081803 (2020)}.

\bibitem{Gupta:2018tensor}
    R.~Gupta, B.~Yoon, T.~Bhattacharya, V.~Cirigliano, Y.-C.~Jang and H.-W.~Lin,
    Flavor diagonal tensor charges of the nucleon from $(2+1+1)$-flavor lattice QCD,
    \href{https://doi.org/10.1103/PhysRevD.98.091501}
    {Phys.\ Rev.\ D \textbf{98}, 091501 (2018)}.

\bibitem{Kurylov:EDM}
    A.~Kurylov, G.~C.~McLaughlin and M.~J.~Ramsey-Musolf,
Constraints on $T$-odd, $P$-even interactions from electric dipole moments, reexamined,
    \href{https://doi.org/10.1103/PhysRevD.63.076007}
{Phys.\ Rev.\ D \textbf{63}, 076007 (2001)}.

\bibitem{Barrett:Truong}
    B.~Barrett and T.~N.~Truong,
Analysis of $\eta^0,X^0\to\pi^+\pi^-\gamma$ with a possible $C$ violation,
    \href{https://doi.org/10.1103/PhysRev.147.1161}
{Phys.\ Rev. \textbf{147}, 1161 (1966)}.

\bibitem{Thaler:1972}
    J.~J.~Thaler, J.~A.~Appel, A.~Kotlewski,
	J.~G.~Layter, W.~Lee and S.~Stein,
	Charge asymmetry in the decay
		$\eta\to\pi^+\pi^-\gamma$,
    \href{https://doi.org/10.1103/PhysRevLett.29.313}
	{Phys.\ Rev.\ Lett. \textbf{29}, 313 (1972)}.

\bibitem{Jane:1974}
    M.~R.~Jane, B.~D.~Jones, N.~H.~Lipman, D.~P.~Owen, B.~K.~Penney,
	T.~G.~Walker, M.~Gettner, P.~Grannis, H.~Uto, J.~Anderson
	\textit{et al.},
	A measurement of the charge asymmetry in the decay
		$\eta\to\pi^+\pi^-\gamma$,
    \href{https://doi.org/10.1016/0370-2693(74)90028-8}
	{Phys.\ Lett.\ B \textbf{48}, 265 (1974)}.

\bibitem{WASA:2012PiPiGamma}
    P.~Adlarson \textit{et al.} (WASA-at-COSY),
	Exclusive measurement of the $\eta\to\pi^+\pi^-\gamma$ decay,
    \href{https://doi.org/10.1016/j.physletb.2011.12.027}
	{Phys.\ Lett.\ B \textbf{707}, 243 (2012)}.

\bibitem{Kimura:2018Dalitz}
    D.~Kimura, T.~Morozumi and H.~Umeeda,
	Analysis of Dalitz decays with intrinsic parity-violating
	interactions in resonance chiral perturbation theory,
    \href{https://doi.org/10.1093/ptep/pty122}
	{Prog.\ Theor.\ Exp.\ Phys. \textbf{2018}, 123B02}.

\bibitem{Stollenwerk:2011zz}
    F.~Stollenwerk, C.~Hanhart, A.~Kupsc, U.-G.~Mei{\ss}ner and A.~Wirzba,
	Model-independent approach to $\eta\to\pi^+\pi^-\gamma$ and
		$\eta'\to\pi^+\pi^-\gamma$,
    \href{https://doi.org/10.1016/j.physletb.2011.12.008}
	{Phys.\ Lett.\ B \textbf{707}, 184 (2012)}.

\bibitem{Akdag:2022rhu}
    H.~Akdag, B.~Kubis and A.~Wirzba,
	$C$ and $CP$ violation in effective field theories,
    \href{https://doi.org/10.1007/JHEP06(2023)154}
	{J.\ High Energy Phys.\ 06 (2023) 154}.

\bibitem{Herczeg:1973Weak}
    P.~Herczeg and P.~Singer,
    Weak-interaction effects in $\eta\to\pi^+\pi^-\gamma$,
    \href{https://doi.org/10.1103/PhysRevD.8.4107}
    {Phys.\ Rev.\ D \textbf{8}, 4107 (1973)}.

\bibitem{Geng:2002Polarization}
    C.~Q.~Geng, J.~N.~Ng and T.~H.~Wu,
    $CP$ violation in the decay $\eta\to\pi^+\pi^-\gamma$,
    \href{https://doi.org/10.1142/S0217732302007697}
    {Mod.\ Phys.\ Lett.\ A \textbf{17}, 1489 (2002)}.

\bibitem{Mannel:2012EDM}
{\revision{}T.~Mannel and N.~Uraltsev,
	Loop-less electric dipole moment of the nucleon in the Standard Model,
    \href{https://doi.org/10.1103/PhysRevD.85.096002}
	{Phys.\ Rev.\ D \textbf{85}, 096002 (2012)}.}


\bibitem{BESIII:2021EtaBF}
    M.~Ablikim \textit{et al.} (BESIII),
	Measurement of the absolute branching fractions of
		$J/\psi\to\gamma\eta$ and $\eta$ decay modes,
    \href{https://doi.org/10.1103/PhysRevD.104.092004}
	{Phys.\ Rev.\ D \textbf{104}, 092004 (2021)}.

\bibitem{BESIII:2023Radiative}
M.~Ablikim \textit{et al.} (BESIII),
Improved measurement of the branching fractions for
$J/\psi\to\gamma\pi^0$, $\gamma\eta$ and $\gamma\eta'$,
\href{https://doi.org/10.1103/PhysRevD.108.092002}
{Phys.\ Rev.\ D \textbf{108}, 092002 (2023)}.

\bibitem{STCF:2023CDR}
{\revision{}M.~Achasov, X.~C.~Ai, L.~P.~An, R.~Aliberti, Q.~An, X.~Z.~Bai,
	Y.~Bai, O.~Bakina, A.~Barnyakov, V.~Blinov \textit{et al.},
	STCF conceptual design report (Volume 1): Physics \& detector,
    \href{https://doi.org/10.1007/s11467-023-1333-z}
	{Front.\ Phys.\ (Beijing) \textbf{19}, 14701 (2024)}.}

\bibitem{ParticleDataGroup:2026cfk}
{\revision{}F.~Takahashi \textit{et al.} (Particle Data Group),
    Review of Particle Physics,
    \href{https://doi.org/10.1142/S0217751X26300115}
    {Int.\ J.\ Mod.\ Phys.\ A \textbf{41}, 2630011 (2026)}.}

\bibitem{Kaiser:2000gs}
    R.~Kaiser and H.~Leutwyler,
	Large $N_c$ in chiral perturbation theory,
    \href{https://doi.org/10.1007/s100520000499}
	{Eur.\ Phys.\ J.\ C \textbf{17}, 623 (2000)}.

\bibitem{Venugopal:1997ru}
    E.~P.~Venugopal and B.~R.~Holstein,
Chiral Anomaly and $\eta$--$\eta'$ Mixing,
    \href{https://doi.org/10.1103/PhysRevD.57.4397}
{Phys.\ Rev.\ D \textbf{57}, 4397 (1998)}.

\bibitem{Geng:2025HLS}
{\revision{}    C.-Q.~Geng, C.-W.~Liu and Y.-L.~Wu,
    Identify hadron anomalous couplings at colliders,
    \href{https://doi.org/10.1007/JHEP07(2025)119}{J.\ High Energy Phys.\ 07 (2025) 119}.}

\bibitem{Wess:1971yu}
{\revision{}J.~Wess and B.~Zumino,
	Consequences of anomalous Ward identities,
    \href{https://doi.org/10.1016/0370-2693(71)90582-X}
	{Phys.\ Lett.\ B \textbf{37}, 95 (1971)}.}

\bibitem{Witten:1983tw}
{\revision{}E.~Witten,
	Global Aspects of Current Algebra,
    \href{https://doi.org/10.1016/0550-3213(83)90063-9}
	{Nucl.\ Phys.\ B \textbf{223}, 422 (1983)}.}

\bibitem{Pelaez:2024D2}
{\revision{}    J.~R.~Pel\'aez, P.~Rab\'an and J.~Ruiz de Elvira,
    Global parametrizations of $\pi\pi$ scattering with dispersive
    constraints: Beyond the S0 wave,
    \href{https://doi.org/10.1103/PhysRevD.111.074003}
    {Phys.\ Rev.\ D \textbf{111}, 074003 (2025)}.}

\bibitem{CrystalBall:2005C}
	B.~M.~K.~Nefkens \textit{et al.} (Crystal Ball),
	Test of charge conjugation invariance,
    \href{https://doi.org/10.1103/PhysRevLett.94.041601}
	{Phys.\ Rev.\ Lett. \textbf{94}, 041601 (2005)}.

\bibitem{Shi:2024Eta3pi}
  J.~Shi, J.~Liang and S.~Gardner,
  Revisiting $C$ and $CP$ violation in $\eta\to\pi^+\pi^-\pi^0$ decay,
    \href{https://doi.org/10.1103/PhysRevD.110.055039}
  {Phys. Rev. D \textbf{110}, 055039 (2024)}.

\bibitem{Gasser:1985Eta}
	J.~Gasser and H.~Leutwyler,
	$\eta\to3\pi$ to one loop,
    \href{https://doi.org/10.1016/0550-3213(85)90494-8}
	{Nucl.\ Phys.\ B \textbf{250}, 539 (1985)}.

\bibitem{Colangelo:2018Eta}
	G.~Colangelo, S.~Lanz, H.~Leutwyler and E.~Passemar,
	Dispersive analysis of $\eta\to3\pi$,
    \href{https://doi.org/10.1140/epjc/s10052-018-6377-9}
	{Eur.\ Phys.\ J.\ C \textbf{78}, 947 (2018)}.

\bibitem{Akdag:2021Dalitz}
{\revision{}H.~Akdag, T.~Isken and B.~Kubis,
	Patterns of $C$- and $CP$-violation in hadronic $\eta$ and $\eta'$ three-body decays,
    \href{https://doi.org/10.1007/JHEP02(2022)137}
	{J.\ High Energy Phys.\ 02 (2022) 137}
	[\href{https://doi.org/10.1007/JHEP12(2022)156}
	{Erratum, J.\ High Energy Phys.\ 12 (2022) 156}].}

\bibitem{KLOE:2016Dalitz}
	A.~Anastasi \textit{et al.} (KLOE-2),
	Precision measurement of the $\eta\to\pi^+\pi^-\pi^0$
	Dalitz plot distribution with the KLOE detector,
    \href{https://doi.org/10.1007/JHEP05(2016)019}
	{J.\ High Energy Phys.\ 05 (2016) 019}.

\bibitem{BESIII:2023Dalitz}
	M.~Ablikim \textit{et al.} (BESIII),
	Precision measurement of the matrix elements for
	$\eta\to\pi^+\pi^-\pi^0$ and $\eta\to\pi^0\pi^0\pi^0$ decays,
    \href{https://doi.org/10.1103/PhysRevD.107.092007}
	{Phys.\ Rev.\ D \textbf{107}, 092007 (2023)}.


\end{thebibliography}
\end{document}